\documentclass[trackchanges,resetfootnote]{aastex701}

\usepackage{bm}
\usepackage{amsmath}
\usepackage{booktabs}
\usepackage{multirow}
\usepackage{makecell}
\usepackage{graphicx}
\usepackage{siunitx}

\begin{document}

\title{KLTP for Profiling Atmospheric Optical Turbulence at Dome A, Antarctica: Methodology, Instrumentation, and First Measurements} 

\author[0009-0009-6085-663X]{Ji Ouyang}
\affiliation{National Astronomical Observatories, Chinese Academy of Sciences, Beijing 100101, China}
\affiliation{School of Astronomy and Space Science, University of Chinese Academy of Sciences, Beijing 100049, China}
\email{ouyangji@bao.ac.cn}

\author[0000-0003-3317-4771]{Yi Hu}
\altaffiliation{Corresponding Author}
\affiliation{National Astronomical Observatories, Chinese Academy of Sciences, Beijing 100101, China}
\email[show]{huyi@nao.cas.cn}

\author[0000-0002-6796-124X]{Zhaohui Shang}
\affiliation{National Astronomical Observatories, Chinese Academy of Sciences, Beijing 100101, China}
\email{zshang@gmail.com}

\author[0000-0001-5898-1487]{Qijun Yao}
\affiliation{Purple Mountain Observatory, Chinese Academy of Sciences, Nanjing 210023, China}
\email{qjyao@pmo.ac.cn}

\author[0000-0002-8289-8242]{Paul Hickson}
\affiliation{Department of Physics and Astronomy, University of British Columbia, Vancouver, British Columbia, Canada}
\email{hickson@physics.ubc.ca}

\author[0000-0003-1412-2028]{Michael C. B. Ashley}
\affiliation{School of Physics, University of New South Wales, Sydney, New South Wales, Australia}
\email{m.ashley@unsw.edu.au}

\author[0000-0002-6077-6287]{Bin Ma}
\affiliation{School of Physics and Astronomy, Sun Yat-sen University, Zhuhai 519082, China}
\affiliation{CSST Science Center for the Guangdong-Hong Kong-Macau Greater Bay Area, Zhuhai 519082, China}
\email{mabin3@mail.sysu.edu.cn}

\author[0009-0002-0430-029X]{Xiaohui Guo}
\affiliation{Yunnan Astronomical Observatory, Chinese Academy of Sciences, Kunming 650216, China}
\affiliation{School of Astronomy and Space Science, University of Chinese Academy of Sciences, Beijing 100049, China}
\email{guoxiaohui@ynao.ac.cn}

\author[0000-0003-4147-8759]{Xu Yang}
\affiliation{National Astronomical Observatories, Chinese Academy of Sciences, Beijing 100101, China}
\email{xuyang@bao.ac.cn}

\author[0009-0003-5592-3734]{Zhongnan Dong}
\affiliation{National Astronomical Observatories, Chinese Academy of Sciences, Beijing 100101, China}
\email{dongzn@bao.ac.cn}

 \begin{abstract}

    Long-term monitoring of atmospheric optical turbulence is critical for astronomical site testing and for designing and operating astronomical facilities and adaptive optics (AO) systems. Dome A, located on the Antarctic Plateau, is an exceptional astronomical site due, in part, to offering excellent seeing. Nevertheless, measurements of the optical turbulence profile at this site have been limited. To address this gap, we developed and installed a lunar turbulence profiler (LTP), Kunlun Turbulence Profiler (KLTP), at Dome A in 2025 January. This paper details the KLTP's theoretical foundations, instrumentation, and turbulence reconstruction methods. The KLTP is tailored for reliable operation on the Antarctic Plateau. We refined the existing maximum entropy (MaxEnt) method and developed a basis function expansion (BFE) method to reconstruct atmospheric turbulence profiles with high accuracy and computational efficiency. Simulation results show that both algorithms are effective and robust across a range of turbulence conditions, particularly within the 10-1000 m altitude range. The average relative error (RE) in the retrieved seeing is under 10\%. Analyses of the available observational data at Dome A indicate a strong yet shallow boundary layer, consistent with prior expectations and studies, enabling observations that benefit from weak free-atmosphere turbulence and achieve excellent image quality. Future measurements will facilitate statistical characterization of turbulence and its meteorological dependence, supporting telescope development on the Antarctic Plateau.

\end{abstract}


\section{Introduction} \label{sec:intro} 

    The refractive index structure constant ($C_n^2$) profile, whose light-path integral is used to derive seeing, characterizes the vertical distribution of atmospheric optical turbulence intensity. This turbulence degrades the imaging quality of ground-based telescopes through three primary mechanisms: blurring, scintillation, and image motion. Consequently, $C_n^2$ as a function of altitude is a critical parameter for astronomical site testing. Sites with excellent astronomical potential typically exhibit weak atmospheric turbulence \citep{Els+2009}. Adaptive optics (AO) systems mitigate the impact of atmospheric optical turbulence by detecting distorted wavefronts with a wavefront sensor (WFS) and applying corrections with a fast-response deformable mirror (DM). With AO correction, the image quality can approach or even reach the diffraction limit. AO systems have been widely implemented on advanced telescopes and have demonstrated their effectiveness, including at Keck \uppercase\expandafter{\romannumeral2} \citep{Wizinowich+2006}, Gemini North \citep{Rigaut+2014}, and Very Large Telescope (VLT) \citep{Arsenault+2017}. These systems require detailed statistical information about local optical turbulence and related atmospheric parameters, both derived from $C_n^2$ profiles \citep{Davies+2012}. Therefore, long-term monitoring of atmospheric optical turbulence profiles is essential to identify and characterize promising astronomical sites.

    Dome A ($80^\circ 25' 03''\, S,\, 77^\circ 05' 32''\, E$), the highest point on the Antarctic Plateau, is recognized as a promising astronomical site, offering some of the world's best observing conditions due to excellent seeing, low infrared background, high clear-sky rate, extremely low precipitable water vapor (PWV), high atmospheric transmittance, and extended periods of continuous nighttime \citep{Shang+2020, Ma+2020, Yang+2026}. Previous studies indicate that the Antarctic Plateau exhibits distinctive atmospheric characteristics: relatively strong turbulence is confined to a shallow boundary layer, while free-atmosphere turbulence is substantially weaker \citep{Marks+1999, Lascaux+2011}. Since the first Chinese inland research station, Kunlun Station, was constructed at Dome A, many astronomical and site-testing activities have been performed \citep{Yang+2009}. To date, several studies have attempted to characterize turbulence at Dome A. Snodar, an acoustic radar installed at Dome A, reported a boundary layer thickness of 13.9~m but did not provide calibrated turbulence profiles \citep{Bonner+2010}. \cite{Ma+2020} measured the total seeing above 8~m using a Kunlun Differential Image Motion Monitor (KL-DIMM) and found that the median nighttime free-atmosphere seeing is $0.31 "$, with a boundary layer thickness of approximately 14~m. However, the DIMM instrument yields only an integrated measure of seeing and cannot resolve the vertical structure of the $C_n^2$ profile. Consequently, field-measured turbulence profiles and further analysis remain unavailable at Dome A. In contrast, Dome C, another excellent site on the Antarctic Plateau expected to exhibit similar atmospheric conditions to Dome A, has accumulated an extensive record of turbulence profiles from various turbulence monitors owing to its earlier development and scientific exploration. Researchers reported a surface layer turbulence contribution of 95\%, a surface layer thickness of approximately 30~m, and a free atmosphere seeing of $0.36 "$ \citep{Aristidi+2009, Aristidi+2015, Aristidi+2020}. 
    
    Consequently, this work aims to address the lack of turbulence profile measurements at Dome A and to support further exploration and development of the site for astronomical observations. In addition, examining the relationship between atmospheric turbulence and local meteorological parameters, using data from the Kunlun Automatic Weather Station (KLAWS) or reanalysis datasets such as ERA5, may provide further insight into the distinctive atmospheric characteristics. Although the total seeing above the snow surface is comparable to excellent mid-latitude sites \citep{Ma+2020}, most turbulence originates within the lowest few tens of meters above the surface. Therefore, elevating telescopes on high towers or employing a Ground Layer Adaptive Optics (GLAO) system can mitigate strong boundary layer turbulence and enable observations only under substantially weak free-atmosphere seeing \citep{Travouillon+2009}. These factors emphasize the importance of $C_n^2$ profile measurements at astronomical sites on the Antarctic Plateau.

    Atmospheric optical turbulence is typically monitored using instruments based on stellar image motion or scintillation measurements. The DIMM is widely employed to estimate integrated atmospheric seeing from the differential motion of stellar images \citep{Sarazin+1990}. To characterize the vertical distribution of optical turbulence, the Multi-Aperture Scintillation Sensor (MASS) utilizes scintillation measurements through multiple apertures to obtain low-resolution turbulence profiles, primarily in the free atmosphere \citep{Tokovinin+2003}. More detailed profiling can be achieved using the following techniques: SCIntillation Detection And Ranging (SCIDAR), which analyzes spatial correlations of stellar scintillation \citep{Shepherd+2014}; SLOpe Detection And Ranging (SLODAR), which derives turbulence profiles from correlations of wavefront slopes measured with a wavefront sensor \citep{Wilson+2002}; and lunar scintillometer, which reconstructs profiles based on covariances of moonlight intensity measured by distinct photodiodes \citep{Hickson+2004}. These techniques provide complementary information on the vertical structure of turbulence and atmospheric seeing, although their performance varies in altitude coverage, vertical resolution, and instrumental requirements. However, given the harsh environment of the Antarctic Plateau, any turbulence monitor deployed there must overcome challenges such as frost, snow, and extremely low temperatures and operate automatically and reliably for extended periods without manual maintenance, since Kunlun Station is an unattended non-winterover station, which is particularly demanding for the aforementioned $C_n^2$ monitoring methods.

    To overcome the harsh environment at Dome A and characterize local optical turbulence, we developed and installed the Kunlun Turbulence Profiler (KLTP), an Antarctic-specific Lunar Turbulence Profiler (LTP), during the 41st Chinese National Antarctic Research Expedition (CHINARE). The LTP design is based on the Arctic Turbulence Profiler (ATP) for turbulence monitoring in the Canadian High Arctic \citep{Hickson+2013}, with specific modifications tailored to the Antarctic environment (see Section~\ref{sec:ins}). LTP measures moonlight intensity with multiple aligned sensors, calculates covariances of relative intensity fluctuations between each sensor pair, and reconstructs the turbulence profile from these covariances using Kolmogorov turbulence theory. We chose LTP for its automated operation, telescope-free design, and lack of moving components. On this basis, we specifically engineered KLTP for operation on the Antarctic Plateau to withstand the extreme environment and accommodate site-specific characteristics of atmospheric turbulence profiles.

    KLTP has been operating since 2025 January. The instrument operated normally most of the time, except for frost/snow accumulation on certain detector windows, which affected some measurements and made them unsuitable for reliable analysis. Nevertheless, we obtained valuable results on the atmospheric turbulence profile at Dome A, which are expected to inform further investigations of local turbulence and support the design and operation of future large-scale telescopes at Dome A.

    The paper is organized as follows. Section~\ref{sec:theory} establishes the theoretical framework underlying the KLTP measurements. Section~\ref{sec:ins} provides a detailed description of the instrument and its operation. Section~\ref{sec:recon} introduces the turbulence profile reconstruction methods and evaluates their performance through simulations. Section~\ref{sec:result} presents and discusses the observational results obtained at Dome A. Section~\ref{sec:fw} outlines future work and planned improvements. Finally, Section~\ref{sec:conclusion} summarizes the study. 

\section{Theory} \label{sec:theory}

    According to the Kolmogorov turbulence model, within the inertial subrange (the range between the inner scale $l_0$ and the outer scale $L_0$), the refractive index structure function $D_n(r)$ follows a 2/3 power-law dependence on spatial separation $r$ \citep{Kolmogorov+1941}:
    \begin{equation}
        D_n(r)\equiv\langle\left[n(r_1)-n(r_2)\right]^2\rangle=C_n^2 r^{2/3} \quad (l_0 \ll r \ll L_0)
    \end{equation}
    where $C_n^2$ is the refractive index structure constant, which characterizes the intensity of refractive index fluctuations induced by atmospheric turbulence. Then the three-dimensional spatial power spectrum of the refractive index is given by \citep{Tatarski+1961}:
    \begin{equation}
        \varPhi^{(3)}_n(\bm{\kappa}, z)=\frac{\sin(\pi/3)\Gamma(8/3)}{4\pi^2} C_n^2(z) \kappa ^{-11/3}
    \end{equation}
    where $z$ denotes the distance to the turbulent layer, $\bm{\kappa}$ denotes the spatial angular frequency, and $\kappa = |\bm{\kappa}|$.

    According to optical propagation theory, the complex amplitude of the electromagnetic field is defined as:
    \begin{equation}
        \varPsi(\bm{r}) = \varPsi_0 e^{\psi(\bm{r})}= \varPsi_0 e^{\chi(\bm{r})+i\varphi(\bm{r})}
    \end{equation}
    where $\varPsi_0$ is a constant, $\psi$ is the complex phase, $\chi$ and $\varphi$ correspond to the log-amplitude and phase, respectively. Substitute the complex amplitude into the Helmholtz equation under the paraxial approximation, then derive the relation between the two-dimensional power spectrum of the complex amplitude and the three-dimensional power spectrum of the refractive index as follows:
    \begin{align}
        \varPhi^{(2)}_\psi(\bm{\kappa}) =& 2\pi k^2 \int dz \cdot \varPhi^{(3)}_n(\bm{\kappa}, z) \\
        \varPhi^{(2)}_\chi(\bm{\kappa}) =& 2\pi k^2 \int dz \cdot \varPhi^{(3)}_n(\bm{\kappa}, z) \sin^2(\kappa^2z/2k) \\
        \varPhi^{(2)}_\varphi(\bm{\kappa}) =& 2\pi k^2 \int dz \cdot \varPhi^{(3)}_n(\bm{\kappa}, z) \cos^2(\kappa^2z/2k)
    \end{align}
    where $k=2\pi/\lambda$ is the wavenumber, $\lambda$ is the wavelength taken as 500~nm hereafter.
    
    According to the Wiener–Khinchin theorem \citep{Zbilut+2008}, the autocorrelation function is the Fourier transform of the power spectrum for a stationary random process. Thus, the covariance of $\chi$ is given by:
    \begin{equation}
        C_\chi(\bm{r}) = \int d^2\bm{\kappa} \cdot \varPhi^{(2)}_\chi(\bm{\kappa}) e^{i \bm{\kappa \cdot \bm{r}}} = 2\pi k^2 \int dz \int d^2\bm{\kappa} \cdot \varPhi^{(3)}_n(\bm{\kappa}, z) \sin^2(\kappa^2z/2k) e^{i \bm{\kappa \cdot \bm{r}}}
    \end{equation}
    Under the weak-scintillation condition ($|\chi-\langle \chi \rangle| \ll 1$), the relative intensity fluctuation $i$ is determined by the log-amplitude $\chi$ as:
    \begin{equation}
        i \equiv \frac{I}{\langle I \rangle} -1 = \frac{|\varPsi|^2}{ \langle|\varPsi|^2\rangle} -1  = \frac{e^{2\chi}}{\langle e^{2\chi}\rangle} - 1 \simeq 2(\chi- \langle\chi\rangle)
    \end{equation}
    The relative intensity covariance is then given by \citep{Roddier+1981}:
    \begin{equation}
        \begin{split}
        C_i(\bm{r}) \simeq 4C_\chi(\bm{r}) &= 8\pi k^2 \int dz \int d^2 \bm{\kappa} \cdot \varPhi^{(3)}_n(\bm{\kappa}) \sin^2(\kappa^2z/2k) e^{i \bm{\kappa \cdot \bm{r}}} \\
        &= \frac{2\sin(\pi/3)\Gamma(8/3)}{\pi}k^2\int dz \int d^2 \bm{\kappa} \cdot C_n^2\kappa^{-11/3} \sin^2(\kappa^2z/2k) e^{i \bm{\kappa \cdot \bm{r}}}
        \end{split}
    \end{equation}
    This equation can be rewritten as:
    \begin{equation}
        C_i(\bm{r}) = \int dz\cdot C_n^2(z\,\cos\zeta) W(\bm{r}, z) \label{equ:main}
    \end{equation}
    Here, $\zeta$ is the zenith angle, and $W(\bm{r}, z)$ is defined as the response function. In practical lunar observations, the response function is further modified by several spatial filter functions: $F_L$ accounts for the transition from the Kolmogorov spectrum to the von Kármán spectrum given the finite outer scale; $F_S$ accounts for the size and shape of the Moon, determined by its phase and orientation; and $F_D$ accounts for the size and shape of the detectors, determined by the active area of sensors. Consequently, the response function $W(\bm{r}, z)$ is determined as \citep{Hickson+2020}:
    \begin{align}\label{equ:response}
        W(\bm{r}, z) &= \frac{2 \sin(\pi/3)\Gamma(8/3)}{\pi}k^2 \int d^2 \bm{\kappa} \cdot \kappa^{-11/3} \sin^2(\kappa^2z/2k) F_L(\bm{\kappa}) F_S(\bm{\kappa}, z) F_D(\bm{\kappa}) e^{i \bm{\kappa \cdot \bm{r}}}  \\
        F_L(\bm{\kappa}) &= [1+(2\pi/\kappa L_0)^2]^{-11/6} \label{equ:von}  \\
        F_S(\bm{\kappa}, z) &= \left| \int d^2\bm{r} \, I(\bm{r}/z) e^{-i\bm{\kappa} \cdot \bm{r}} \right|^2 \label{equ:moon} \\
        F_D(\bm{\kappa}) &= \left| \int d^2\bm{r} \, R(\bm{r}) e^{-i \bm{\kappa} \cdot \bm{r} } \right|^2
    \end{align}
    where $I(\bm{r}/z)$ denotes the lunar surface brightness as a function of angular position, varying with lunar phase and position angle, and $R(\bm{r})$ represents the detector aperture function, typically a two-dimensional step function with a prescribed shape. Both functions are normalized to unit integral. The outer scale $L_0$ is set to 7.5~m based on measurements at Dome C \citep{Ziad+2008}, assuming that Dome A exhibits similar atmospheric conditions. Moreover, as indicated by Equation~\ref{equ:von}, since the longest baseline is much shorter than the outer scale, the effect of the von Kármán modification in Equation~\ref{equ:von} is relatively small, rendering the response functions insensitive to the specified value of $L_0$.

    \begin{figure}
        \centering
        \includegraphics[width=0.75\linewidth]{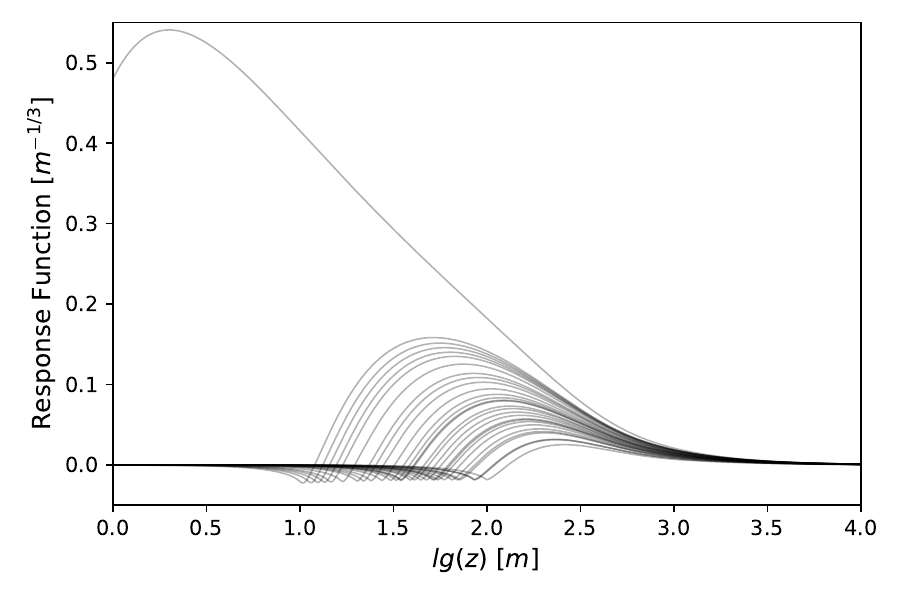}
        \caption{
        Response functions $W(\bm{r},z)$ for a lunar phase of 0$^\circ$ (the angle between the Sun and Earth as seen from the Moon; 0$^\circ$ corresponds to full Moon), Moon altitude of 27.5$^\circ$, position angle of 5$^\circ$, and outer scale of 7.5~m. The curves from top to bottom represent baselines ranging from short to long, with the topmost curve corresponding to the variance. All covariance response functions approach zero at both lower and higher altitudes, defining a sensitive zone approximately within $1<\lg z<3$.
        }
        \label{fig:res}
    \end{figure}

    Fig.~\ref{fig:res} shows example response functions, illustrating the contribution of turbulence at different altitudes to various baselines. At low heights, from a geometrical-optics perspective, the lack of overlap between the two optical paths drives the response function toward zero. In contrast, because the Moon is an extended source, its projected image size increases with altitude, thereby reducing the contribution of high-altitude turbulence \citep{Hickson+2004}. As a result, for KLTP, the typical detectable height range is approximately $1 < \lg z < 3$ ($z$ in meters), varying slightly with lunar phase, position angle, and altitude.

    Unlike other scintillation-based instruments such as MASS and SCIDAR, which exhibit unimodal response functions peaking at distinct heights, KLTP's response functions overlap substantially across different baselines within a narrow near-surface height range. This significant overlap introduces additional challenges for subsequent profile reconstruction from the highly degenerate covariances.

    The reconstruction of the $C_n^2$ profile employs Equation~\ref{equ:main}. We obtain the covariance $C_i$ from measurements acquired by multiple detectors and derive the response function from previous analysis. The profiles are subsequently retrieved through inversion techniques. Finally, the key turbulence parameters are determined as follows \citep{Roddier+1981}:
    \begin{align}
       \varepsilon &= 0.98\frac{\lambda}{r_0}, \\
       r_0 &= \left[0.423\,k^2\int C_n^2(h)\,\mathrm{d}h\right]^{-3/5}, \\
       \theta_0 &= \left[2.914\, k^2\int h^{5/3}C_n^2(h)\,\mathrm{d}h\right]^{-3/5}, \\
       \tau_0 &=\left[2.914\, k^2 \int C_n^2(h)V(h)^{5/3}\,\mathrm{d}h \right]^{-3/5}.
    \end{align}
    Here, $\varepsilon$ is the seeing, $r_0$ is the coherence length (also known as the Fried parameter), $\theta_0$ is the isoplanatic angle, $\tau_0$ is the coherence time, and $V(h)$ is the wind speed profile. These parameters are essential for the design and operation of AO systems in astronomical observations.
    
\section{Instrument} \label{sec:ins}
    
\subsection{Overview} \label{sub:ov}

\begin{figure*}[htbp]
        \centering
        \gridline{
            \fig{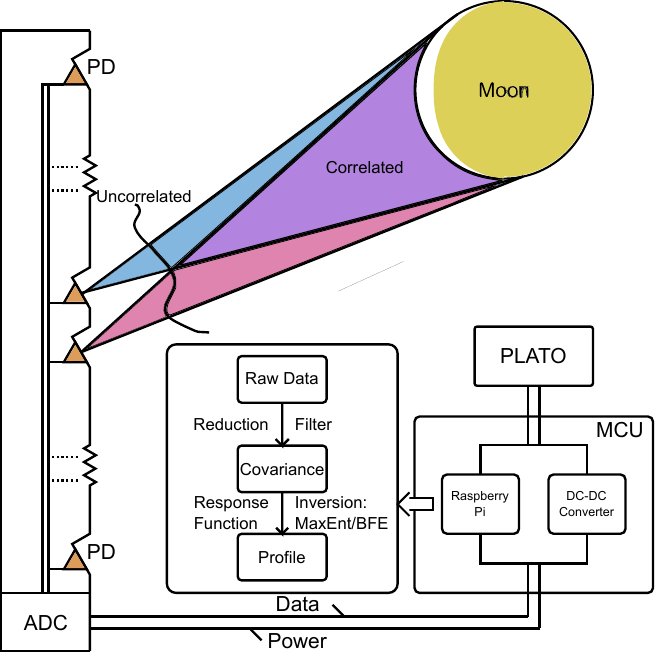}{0.48\textwidth}{(a)}
            \fig{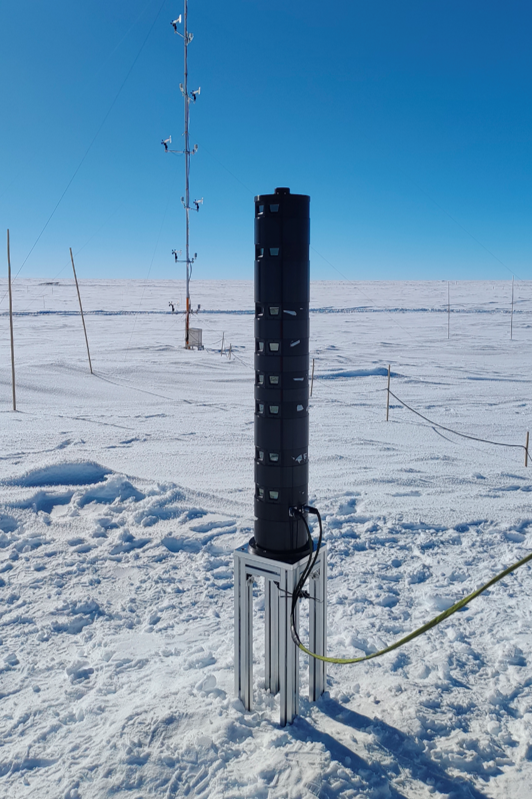}{0.30\textwidth}{(b)}
        }
        \caption{
            Panel (a): schematic diagram illustrating the operating principle of KLTP. Panel (b): photograph of KLTP installed at Dome A.
        }
        \label{fig:kltp}
    \end{figure*}

    KLTP is an automated lunar turbulence profiler developed specifically for Antarctic conditions, with its operating principle illustrated in Fig.~\ref{fig:kltp}a. The instrument simultaneously records moonlight intensity fluctuations using multiple sensors arranged in a vertical column. Since the Moon is an extended source, the optical paths of light received by two separate sensors overlap at specific altitudes. Turbulence within these overlapping regions produces highly correlated fluctuations in the relative intensity detected by sensor pairs. These correlations are subsequently used to derive vertical turbulence profiles based on optical turbulence theory.

    KLTP is installed on a base 1 m above the snow surface at Dome A, as depicted in Fig.~\ref{fig:kltp}b. The instrument is powered by a 24~V supply provided by PLATO-A, a comprehensive research-support facility evolved from PLATO \citep{Lawrence+2008, Ashley+2010}. KLTP consists of 56 sensors arranged on the surface of a metal cylinder in 8 rings and 7 columns, forming 28 baselines and 7 observing sectors in total. Data are collected simultaneously from one sensor column at a sampling frequency of 600~Hz, then amplified by an 8-channel, 16-bit analog-to-digital converter (ADC) and transmitted to the main control unit (MCU) housed within PLATO-A. A Raspberry Pi within the MCU automatically performs in situ data reduction and processing. The relevant software is part of the open-source Telescope Array Operating System (TAOS) project \citep{Hu+2026} \footnote{https://github.com/huyi-naoc/AAOS.git}. All data are synchronized to a remote server via PLATO-A using a satellite network. Redundant backups support the most critical components to ensure continued operation if malfunctions occur at low temperatures.

\subsection{Optical Design} \label{sub:od}
    
    KLTP is installed vertically on the ice surface and operates without any mechanical movement. As the Moon moves across the sky, the system sequentially activates the sensors in each column to track its motion based on their orientation. The instrument employs Hamamatsu S1336-8BK photodiodes as sensors, with an active area of $5.8 \times 5.8~\mathrm{mm}^2$. Each sensor has a field of view of $36^\circ \times 20^\circ$ and a bias elevation angle of $30^\circ$. Consequently, the overall field of view spans $20^\circ$ to $40^\circ$ in altitude and $-126^\circ$ to $126^\circ$ in azimuth, with $0^\circ$ azimuth corresponding to north. Because Dome A's latitude exceeds $80^\circ$, the Moon's maximum altitude is typically below $40^\circ$. An altitude below $20^\circ$ results in an excessively large airmass and a substantially narrowed detectable height range, as the turbulence profile must be corrected to the zenith direction. In addition, the sky is considered dark when the solar altitude falls below $-13^\circ$ \citep{Zou+2010}. Therefore, the Moon is considered observable for KLTP when its altitude exceeds $20^\circ$, and the Sun's altitude is below $-13^\circ$. Observations can be conducted at any lunar phase, except in the rare cases where the lunar irradiance is too low for the sensors to achieve a sufficient signal-to-noise ratio. Under these constraints, the observation season typically extends from April to September, roughly corresponding to the dark winter season at Dome A. Due to the mismatch between the solar and lunar cycles, the annual available observing time varies with a period of approximately 19~years. The period 2025–2030 falls within a relatively favorable phase of this cycle, with an average annual observing time of 569~hours. Under ideal conditions, KLTP can acquire and record data during 98.72\% of the available time over this five-year period.

    Previous studies have shown that the optical turbulence profile typically scales exponentially with height \citep{Tokovinin+2006}. Thus, the 28 baselines provided by eight sensors in each column are preferred to be logarithmically uniformly spaced, since the baseline $r$ and the corresponding sensitive distance $z$ are related by $z \sim 100r$. Given the shallow but intense boundary layer at Dome A, we select baselines to provide sensitivity to turbulence within the lowest few hundred meters of the atmosphere. We use a simple Monte Carlo method to optimize the positions of the eight rings \citep{Guo+2024}. Given the instrument size and desired height range, we constrain the longest and shortest baselines to approximately 1~m and 0.1~m, respectively. Table~\ref{tab:baseline} presents the final configuration.

    \begin{deluxetable*}{ccccccccc}[h]
        \label{tab:baseline}
        \tablecaption{Configuration of KLTP ring positions.}
        \tablehead{
        \colhead{Ring} & \colhead{1} & \colhead{2} & \colhead{3} &
        \colhead{4} & \colhead{5} & \colhead{6} & \colhead{7} & \colhead{8}
        }
        \startdata
        Position (m) & 0.000 & 0.137 & 0.308 & 0.413 & 0.529 & 0.655 & 0.859 & 1.007
        \enddata
    \end{deluxetable*}
    
\subsection{Special Design for Antarctica} \label{sub:sda}

    Installation on the Antarctic Plateau requires the instrument to withstand the harsh environment. Summer temperatures rarely exceed $-40^\circ$C, while winter temperatures typically range from $-50^\circ$C to $-80^\circ$C \citep{Hu+2019}. Consequently, all cables, electronic components, computers, and related hardware must be rated for reliable operation in extremely low temperatures. Another significant challenge is the persistent accumulation of frost on the instrument and its surroundings. To address this, the Moon is passively tracked by switching among sensors with different orientations based on its position, thereby eliminating mechanical motion and preventing ice-induced jamming and other potential mechanical issues. Additionally, frost and snow on the sensor windows may obstruct incoming light, reducing the received flux. Although relative fluctuation is the primary concern, such obstruction can lower the signal-to-noise ratio and, under severe conditions, render the sensor completely blind. As a countermeasure, the sensor windows are coated with indium-tin-oxide (ITO), a commonly used transparent conductive material. Each window is heated by applying electrical power to the ITO coating at approximately 10~W. The generated heat is expected to mitigate frost formation and sublimate accumulated ice, thereby maintaining clear sensor windows. The sensor columns are heated sequentially before operation to minimize the heaters' impact on data acquisition. Finally, aurora, a unique polar phenomenon, may affect moonlight measurements, particularly by introducing fluctuating noise into the signal channel. Therefore, an OD 2.0 long-pass filter with a cutoff wavelength of 700~nm is placed in front of the sensor to suppress partial auroral emissions and other potential emission lines.

\subsection{Data Acquisition and Processing} \label{sub:dap}

    Because atmospheric turbulence-induced intensity fluctuations are small, the raw data collected directly are likely to be dominated by noise. To address this, the acquisition process is divided into direct current (DC) and alternating current (AC) modes. In DC mode, the signal is amplified and recorded as the reference intensity. In AC mode, the fluctuating AC component is extracted using a band-pass filter and subsequently amplified with higher gain. The final DC and AC signal readouts are of similar magnitude. KLTP data acquisition uses a 2-minute sampling period, consisting of 10 seconds of DC-mode data and 110 seconds of AC-mode data. The target relative intensity fluctuations $i(t)$ are derived by dividing the AC values by the mean DC value, serving as a self-calibration method.

    Considering KLTP operates continuously regardless of clouds or other unfavorable observing conditions, we thoroughly assess each record for validity before processing. We discard severely degraded data, while suppressing noise from known interference sources through appropriate filtering (see Section~\ref{sub:noise}). Subsequently, intensity covariances $C_i(r)$ for each baseline are calculated using $i(t)$ from the corresponding sensor pair. We then generate the covariance matrix of measured covariances to account for correlations among baselines. Finally, following the Kolmogorov turbulence model and optical propagation theory, the $C_n^2$ profile is reconstructed from the obtained covariances based on Equation~\ref{equ:main}. The raw data and preliminary processing results are transmitted back in real time via the network, enabling subsequent in-depth and comprehensive analysis.

\subsection{Noise Analysis and Filtering} \label{sub:noise}

    \begin{figure}
        \centering
        \includegraphics[width=0.5\linewidth]{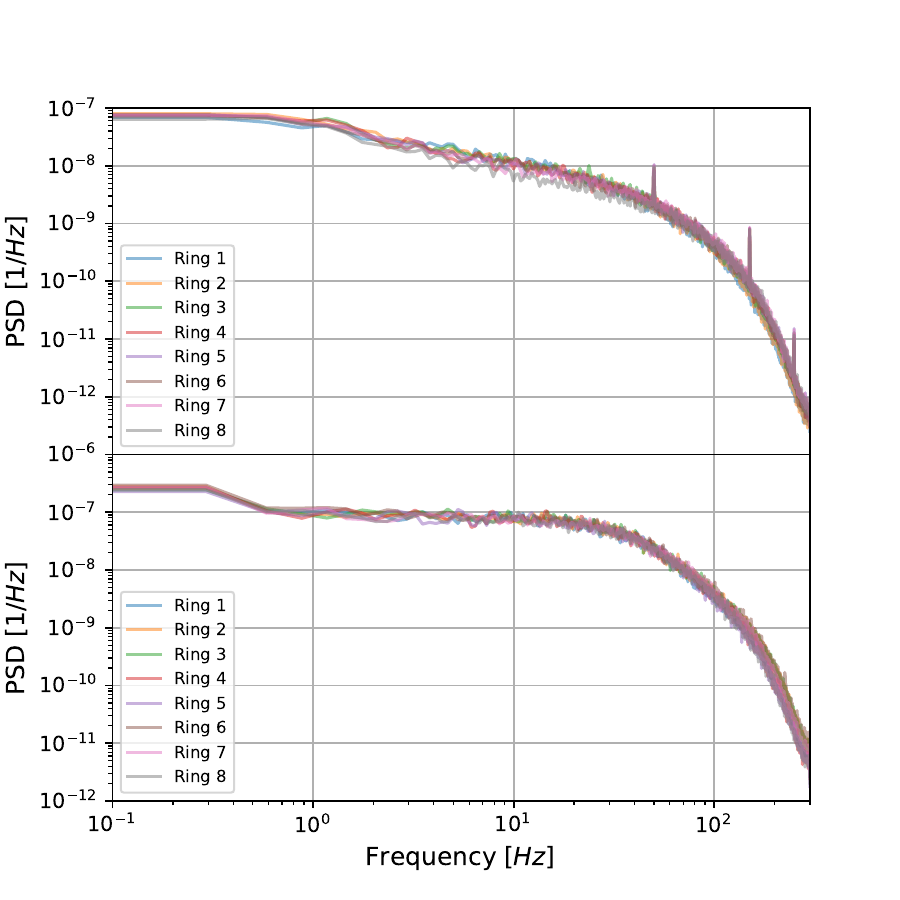}
        \caption{
        Upper panel: PSD of a record from field tests at Lenghu, China, showing low-frequency noise and distinct peaks at 50~Hz, 150~Hz, and 250~Hz. Lower panel: PSD of a record from in situ observations at Dome A, exhibiting only low-frequency noise. The high-frequency roll-off observed in both panels results from the band-pass filter in the AC amplifier.
        }
        \label{fig:psd}
    \end{figure}

    Noise in the AC channel, particularly systematic noise common to all sensors, can introduce a positive bias into the measured covariances, thereby leading to an overestimation of the reconstructed $C_n^2$ profile.

    Noise is introduced primarily through two channels: variations in atmospheric transmittance caused by clouds, fog, or ice crystals, and potential interference from an unstable DC source or other external artificial light sources. The former manifests as low-frequency noise and is removed with a high-pass filter with a cutoff frequency of 0.5~Hz, while the latter appears as peaks at 50~Hz and its harmonics in the power spectral density (PSD) and is eliminated using a median filter that suppresses spectral peaks above 45~Hz. For example, Fig.~\ref{fig:psd} shows PSD for two records: one from field tests at a mid-altitude site and one from observations at Dome A. Notably, spectral analysis at Dome A shows no significant 50-Hz component, likely due to the stable DC power supply provided by PLATO-A at Kunlun Station.

\section{Turbulence Reconstruction} \label{sec:recon}

    Equation~\ref{equ:main} is a typical Fredholm integral equation of the first kind, where $W(\bm{r}, z)$ is the kernel function. For computational convenience, it can be converted into matrix form:
    \begin{equation}\label{equ:matrix}
        \bm{c} = H\bm{u}
    \end{equation}
    Here, $\bm{c}$ is a vector containing the covariances from all baselines, $\bm{u}$ is an 800-element $zC_n^2(z)$ profile with uniform logarithmic spacing over 1--10,000~m, and $H = W\Delta\ln z$, where $W$ is the matrix representation of the response functions for all baselines and heights, and $\Delta\ln z$ is the logarithmic interval of $z$. We reconstruct the turbulence profile by solving Equation~\ref{equ:matrix}.

    The response function varies with observing conditions. According to Equation~\ref{equ:moon}, it depends on the Moon's shape, defined by its phase and orientation. Because the instrument is stationary, the effective baseline length also varies with the Moon's altitude. The calculation incorporates all of these factors. Additionally, calculating the response function is computationally intensive, making real-time computation impractical. Therefore, we compute all response functions in advance, categorizing the Moon's phase, altitude, and orientation in 1-degree, 5-degree, and 10-degree increments, respectively. During reconstruction, the required response function is selected from the precomputed set. This grouping maintains the error within 5\% and enables real-time data processing.

    Equation~\ref{equ:matrix} represents an ill-posed inversion problem that is highly sensitive to weak interference and allows many plausible solutions consistent with the measured covariances. To obtain the most probable $C_n^2$ profile, we proposed two feasible approaches. First, we refined the maximum entropy (MaxEnt) method, a classical approach proven effective for solving ill-posed inversion problems, such as image reconstruction \citep{Starck+2001} and analytic continuation \citep{Silver+1990}. Second, inspired by the Galerkin method \citep{Babolian+1979}, we developed a new inversion approach termed the basis function expansion (BFE) method, which offers a fast and efficient way to simplify the inversion problem while maintaining the accuracy and smoothness of the reconstructed profile. In addition, we considered the hybrid approach combining these two methods.

    We evaluate the feasibility and robustness of these methods through detailed simulations and analyses, as presented in Sec.~\ref{sub:sim}.

\subsection{Maximum Entropy Method}\label{sub:me}

    The MaxEnt method employs an entropy function as the regularization term. In this approach, we define a merit function analogous to that of \cite{Hickson+2020}:
    \begin{equation}
        Q(\bm{u}) = \lambda E(\bm{u}) + S(\bm{u})
    \end{equation}
    Here, $\lambda$ denotes the regularization parameter, $E(u)$ is the likelihood function, and $S(u)$ is the entropy function as introduced by \cite{Skilling+1984}:
    \begin{align}
        E(\bm{u})&=-\frac{1}{2}(H\bm{u}-\bm{c})^T\Sigma ^{-1}(H\bm{u}-\bm{c}) \\
        S(\bm{u})&=-\sum_j\left[u_j\ln\frac{u_j}{u_{0j}}-u_j+u_{0j} \right]
    \end{align}
    where $\Sigma^{-1}$ is the inverse covariance matrix of the measured covariances, and $\bm{u_0}$ is an initial guess for $\bm{u}$ that serves as a Bayesian prior. The covariance matrix $\Sigma$ accounts for unintended correlations among variables that may result from circuit crosstalk or external disturbances, and its inverse suppresses these correlations. In practice, the covariance matrix $\Sigma$ is calculated from measured covariances over one or more nights.
 
    Maximizing the merit function $Q(\bm{u})$ is equivalent to solving:
    \begin{equation}
        f(\bm{u})\equiv \ln \bm{u}-\ln \bm{u_0}+\lambda H^T\Sigma^{-1}(H\bm{u}-\bm{c})=\bm{0}
    \end{equation}
    The commonly used Newton–Raphson iteration is applied to obtain a reasonable solution $\bm{u}$ as the reconstructed profile.

    The MaxEnt method introduces two hyperparameters, the prior profile $\bm{u_0}$ and the regularization parameter $\lambda$, which significantly influence the results. To account for temporal continuity, the prior is based on results from preceding periods, while a flat profile serves as the initial prior to avoid introducing spurious features. The optimal value of $\lambda$ is determined using an adaptive approach based on the L-curve criterion \citep{Hansen+1992}. The L-curve plots the solution norm against the residual norm on a log-log scale for various $\lambda$ values. This L-shaped curve illustrates the trade-off between fidelity to the observations and solution stability. The corner of the L-curve typically indicates the optimal $\lambda$, balancing over-smoothing and overfitting to measurement noise. \cite{Kaufmann+2023} further developed the L-curve criterion, introducing an efficient empirical fitting method for the analytic continuation problem. Given the similarity of the problem, we adopt the same approach to determine the regularization parameter $\lambda$. However, this improvement comes with a considerable increase in computational time.

\subsection{Basis Function Expansion Method} \label{sub:bfe}

    The BFE method is proposed to simplify the inversion problem while preserving the dominant features of the turbulence profile. In this approach, the $C_n^2$ profile is expressed as a linear combination of basis functions. Here, Gaussian functions centered at distinct heights are employed:
    \begin{equation}
        u(z) = \sum_{i} \omega_i f_i(z)
    \end{equation}
    where $f_i(z)$ denotes a set of Gaussian functions and $\omega_i$ are the corresponding coefficients. Equation~\ref{equ:matrix} is then transformed as follows:
    \begin{equation} \label{equ:bfe}
        \bm{c}=H \bm{u}=HF\bm{\omega}= A\bm{\omega}
    \end{equation}
    where $F=[\bm f_1~\bm f_2~\bm f_3~...~\bm f_n]$ is the basis function matrix, $\bm{\omega}=[\omega_1~\omega_2~\omega_3~...~\omega_n]^T$ is the coefficient vector, and $A\equiv HF$. Subsequently, Equation~\ref{equ:bfe}, a reduced matrix equation with fewer dimensions than the original, is solved using non-negative least squares with Tikhonov regularization. This well-established method for ill-posed inversion problems yields the coefficients and determines the $C_n^2$ profile. Similarly, we apply the inverse covariance matrix $\Sigma^{-1}$ to suppress correlations, and we use the L-curve criterion to determine the regularization parameter.

    Basis function selection is heuristic, based on the specific kernel function. In this approach, the position and width of the Gaussian basis functions are determined by the baseline gradient of response functions: Gaussian functions are sparse and broad in relatively flat regions, and dense and narrow in steep regions. This enables higher resolution in more sensitive and better-constrained regions, and lower resolution elsewhere. In practice, the number of basis functions is typically set equal to the number of baselines. The expansion inherently limits the ability to reproduce minor details in the turbulence profiles. However, because the target profile has far more grid points than independent measurements, the achievable vertical resolution is fundamentally constrained by the number of baselines. As a result, the BFE method reduces computational complexity while preserving feature information as much as possible within the credible range.
    
\subsection{Hybrid Method}\label{sub:hy}

    Despite these optimizations, the MaxEnt process remains uncertain about its hyperparameters. In contrast, BFE tends to over-smooth the profile and overlook local details. Therefore, it seems reasonable to consider a combined approach, using the BFE output as the input prior for MaxEnt. In this scheme, BFE addresses gaps in prior knowledge, while MaxEnt can help recover missing details that may result from the particular distribution of basis functions.

    However, a concern arises because the BFE result already incorporates information from the measurements, making it potentially unsafe to use as a prior for another method, as this could probably amplify noise and introduce significant spurious features in the reconstructed profile. For reference, \cite{Gunnarsson+2010} attempted to iteratively apply the MaxEnt method, using the previous output as the next prior, but found the final result noisy. Our preliminary tests also support this observation, so we do not adopt the hybrid method.

\subsection{Simulation} \label{sub:sim}

    To evaluate the feasibility of these reconstruction methods, we conduct simulations under various conditions. The turbulence models considered include a simple step model (model A), a power-law decay model (model B), and the widely recognized Hufnagel–Valley (HV) model (model C). To account for the unique characteristics of Antarctic turbulence, $C_n^2$ profiles measured at Dome C by balloon-borne microthermal sensors \citep{Aristidi+2012} are also used as references (model D). We use the response functions shown in Fig.~\ref{fig:res} to generate covariances. To incorporate measurement uncertainties, we add random Gaussian-distributed relative errors to the covariances. For statistical robustness, we run 30 independent simulations with distinct random seeds for each model and noise level. We then reconstruct the resulting data using MaxEnt and BFE methods, followed by a comprehensive analysis of the reconstructed $C_n^2$ profiles.

    \begin{figure}
        \centering
        \includegraphics[width=1\textwidth, trim=4cm 2cm 4cm 2cm, clip]{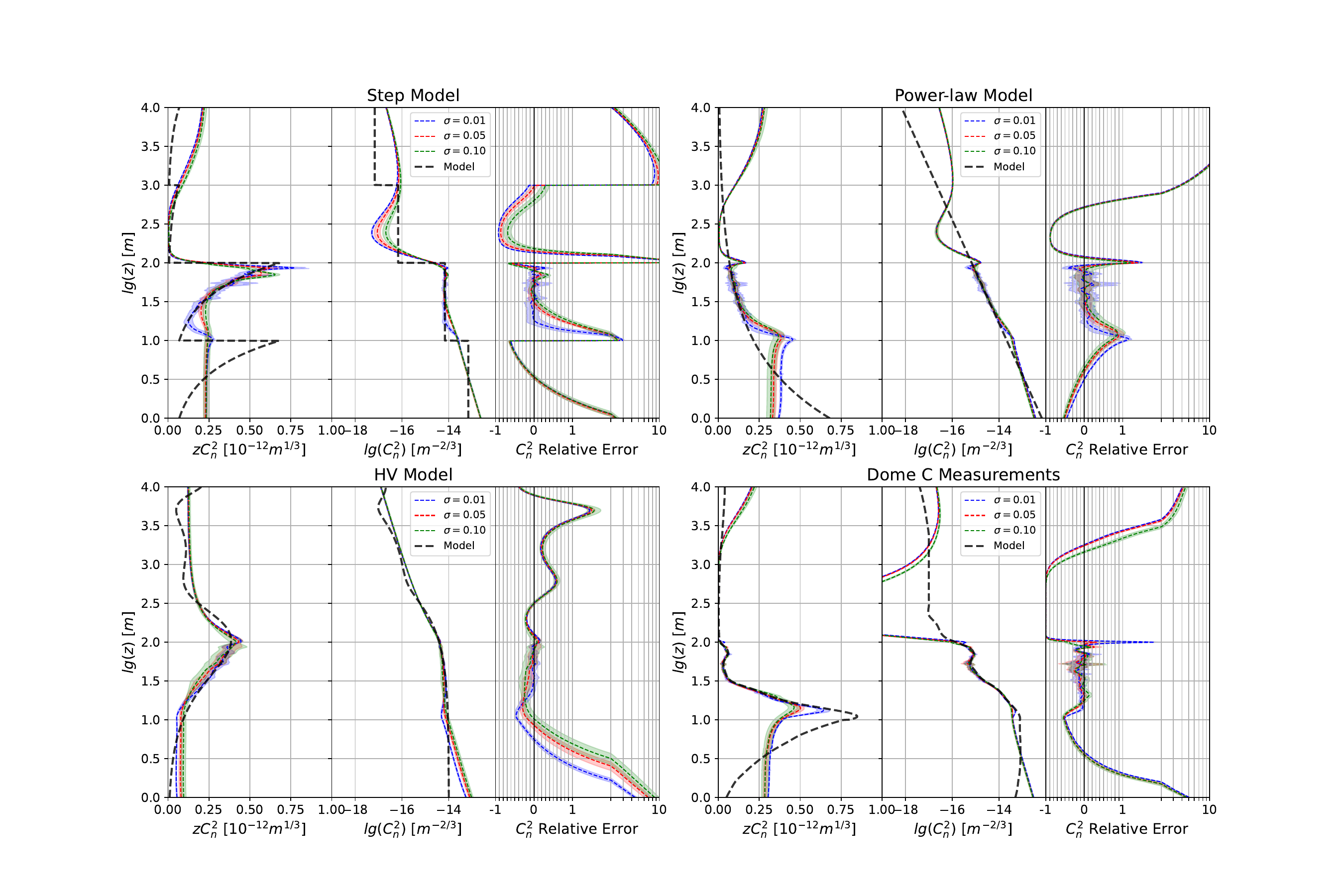}
        \caption{
        Reconstruction results using the MaxEnt method for different models and noise levels. The models include the step model (model A), power-law decay model (model B), HV model (model C), and Dome C measurements (model D). Gaussian random noise was added as relative errors, with $\sigma$ values of 0.01, 0.05, and 0.1. The three subpanels show the $zC_n^2$ profile, $\lg C_n^2$ profile, and the $C_n^2$ relative error compared to the reference model, respectively.
        }
        \label{fig:sim_mem}
    \end{figure}

    \begin{figure}
        \centering
        \includegraphics[width=1\textwidth, trim=4cm 2cm 4cm 2cm, clip]{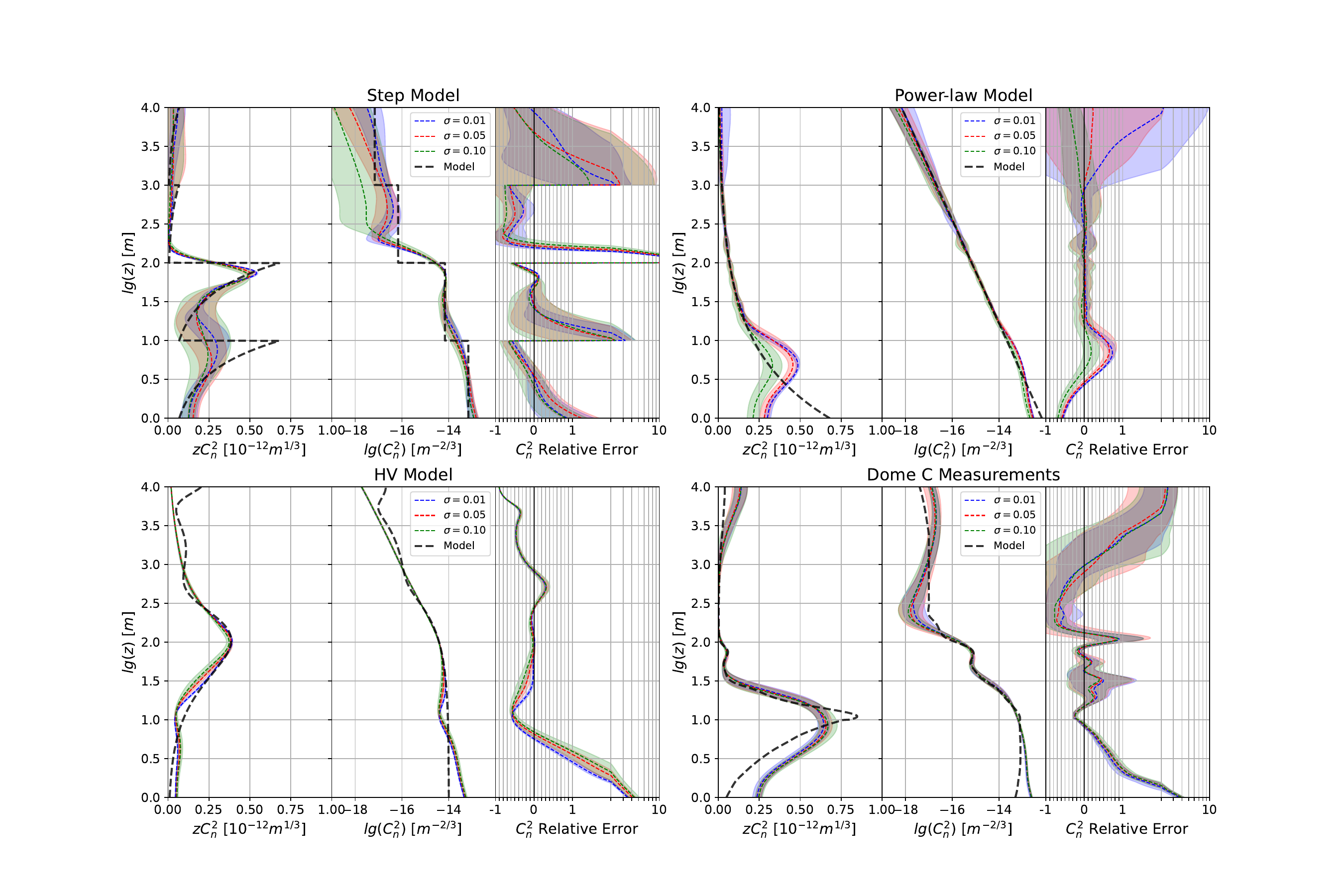}
        \caption{Same as Fig.~\ref{fig:sim_mem}, but for reconstruction using the BFE method.}
        \label{fig:sim_bfe}
    \end{figure}

    {\tiny 
    \begin{table*}[htbp] 
        \centering
        \caption{Evaluation of simulation results for the MaxEnt and BFE methods across different models and noise levels.}
        \label{tab:sim}
        \footnotesize
        \setlength{\tabcolsep}{1pt}
        
        \begin{tabular}{c|c|c@{\hspace{1pt}}c@{\hspace{1pt}}c@{\hspace{1pt}}c@{\hspace{1pt}}c|c@{\hspace{1pt}}c@{\hspace{1pt}}c@{\hspace{1pt}}c@{\hspace{1pt}}c}
            \toprule
            
            & & \multicolumn{5}{c|}{MaxEnt}
            & \multicolumn{5}{c}{BFE} \\
            \cmidrule(lr){3-12}
            
            Model & $\sigma$ & \shortstack{RMSE\\$\times 10^{-14}$}
            & \shortstack{RE\,[\%]\\$lgz\in[0,1)$} & \shortstack{RE\,[\%]\\$lgz\in[1,2)$} & \shortstack{RE\,[\%]\\$lgz\in[2,3)$} & \shortstack{RE\,[\%]\\$lgz\in[3,4)$} & \shortstack{RMSE\\$\times 10^{-14}$}
            & \shortstack{RE\,[\%]\\$lgz\in[0,1)$} & \shortstack{RE\,[\%]\\$lgz\in[1,2)$} & \shortstack{RE\,[\%]\\$lgz\in[2,3)$} & \shortstack{RE\,[\%]\\$lgz\in[3,4)$} \\
            
            \midrule
            
            \multirow[c]{3}{*}{A}
            & 0.01
            & $11.5$
            & $-6.33^{+1.06}_{-1.07}$
            & $+3.65^{+8.51}_{-9.00}$
            & $-14.27^{+2.76}_{-2.82}$
            & $+180.91^{+1.33}_{-1.34}$
            & 8.74
            & $-11.24^{+11.21}_{-12.24}$
            & $+5.72^{+9.33}_{-9.91}$
            & $+15.41^{+14.98}_{-15.76}$
            & $+25.88^{+51.41}_{-73.71}$ \\
            
            & 0.05
            & 12.2
            & $-8.06^{+2.52}_{-2.56}$
            & $+7.68^{+4.77}_{-4.92}$
            & $-3.48^{+6.89}_{-7.23}$
            & $+190.41^{+6.42}_{-6.52}$
            & 9.44
            & $-11.43^{+14.29}_{-16.03}$
            & $+2.68^{+17.75}_{-20.09}$
            & $+15.01^{+24.51}_{-26.36}$
            & $+11.61^{+109.24}_{-111.61}$ \\
            
            & 0.10
            & 13.0
            & $-7.05^{+4.21}_{-4.34}$
            & $+9.44^{+5.01}_{-5.17}$
            & $+11.35^{+8.36}_{-8.80}$
            & $+205.52^{+12.07}_{-12.40}$
            & 9.81
            & $-17.99^{+19.44}_{-23.19}$
            & $+1.88^{+21.80}_{-25.51}$
            & $+12.28^{+35.43}_{-29.76}$
            & $+3.64^{+105.17}_{-103.64}$ \\
            
            \midrule
            
            \multirow{3}{*}{B}
            & 0.01
            & 13.0
            & $-2.81^{+1.06}_{-1.07}$
            & $+13.71^{+11.49}_{-12.32}$
            & $-6.47^{+1.18}_{-1.19}$
            & $+431.93^{+2.04}_{-2.04}$
            & 9.56
            & $-0.84^{+2.50}_{-2.54}$
            & $+7.50^{+4.45}_{-4.57}$
            & $-0.39^{+12.19}_{-13.27}$
            & $+39.64^{+115.31}_{-139.64}$ \\
            
            & 0.05
            & 13.5
            & $-9.72^{+2.63}_{-2.68}$
            & $+17.86^{+7.61}_{-7.95}$
            & $-7.44^{+2.78}_{-2.84}$
            & $+439.18^{+9.57}_{-9.69}$
            & 9.61
            & $-4.37^{+4.74}_{-4.91}$
            & $+7.79^{+10.24}_{-10.93}$
            & $+0.69^{+14.95}_{-16.62}$
            & $+7.75^{+53.00}_{-89.44}$ \\
            
            & 0.10
            & 13.9
            & $-12.16^{+3.99}_{-4.11}$
            & $+20.04^{+9.44}_{-9.96}$
            & $-8.40^{+4.66}_{-4.83}$
            & $+447.41^{+18.73}_{-19.16}$
            & 10.6
            & $-20.48^{+8.06}_{-8.64}$
            & $-0.34^{+12.41}_{-13.53}$
            & $-0.67^{+16.09}_{-18.07}$
            & $-12.61^{+22.80}_{-27.80}$ \\
            
            \midrule
            
            \multirow{3}{*}{C}
            & 0.01
            & 3.59
            & $+21.77^{+4.44}_{-4.55}$
            & $-3.99^{+5.17}_{-5.36}$
            & $+2.54^{+0.74}_{-0.74}$
            & $+17.60^{+0.49}_{-0.49}$
            & 3.90
            & $+20.60^{+2.97}_{-3.02}$
            & $-5.37^{+1.40}_{-1.41}$
            & $+1.61^{+0.70}_{-0.70}$
            & $-36.17^{+0.78}_{-0.79}$ \\
            
            & 0.05
            & 4.22
            & $+54.20^{+10.38}_{-10.87}$
            & $-6.39^{+6.29}_{-6.58}$
            & $+1.84^{+2.22}_{-2.25}$
            & $+19.01^{+2.35}_{-2.38}$
            & 4.33
            & $+33.21^{+9.00}_{-9.42}$
            & $-10.09^{+3.47}_{-3.56}$
            & $+0.98^{+1.89}_{-1.91}$
            & $-35.58^{+1.94}_{-1.98}$ \\
            
            & 0.10
            & 4.95
            & $+73.97^{+15.49}_{-16.48}$
            & $-7.99^{+8.69}_{-9.27}$
            & $+0.72^{+3.66}_{-3.75}$
            & $+20.62^{+4.61}_{-4.73}$
            & 4.80
            & $+39.41^{+13.30}_{-14.21}$
            & $-14.26^{+5.50}_{-5.75}$
            & $-0.25^{+3.00}_{-3.07}$
            & $-35.63^{+2.96}_{-3.05}$ \\
            
            \midrule
            
            \multirow{3}{*}{D}
            & 0.01
            & 11.4
            & $+4.37^{+0.69}_{-0.69}$
            & $-11.99^{+3.25}_{-3.34}$
            & $-71.41^{+1.72}_{-1.79}$
            & $+94.98^{+0.99}_{-0.99}$
            & 9.19
            & $+25.41^{+5.59}_{-5.76}$
            & $-0.14^{+10.04}_{-10.76}$
            & $-13.79^{+28.14}_{-36.43}$
            & $+82.59^{+37.39}_{-43.44}$ \\
            
            & 0.05
            & 12.1
            & $+0.10^{+2.25}_{-2.29}$
            & $-15.66^{+3.35}_{-3.44}$
            & $-80.77^{+3.03}_{-3.39}$
            & $+98.79^{+4.12}_{-4.18}$
            & 9.58
            & $+27.92^{+4.16}_{-4.25}$
            & $-0.99^{+10.58}_{-11.40}$
            & $-9.56^{+42.12}_{-61.20}$
            & $+76.59^{+41.78}_{-49.85}$ \\
            
            & 0.10
            & 12.6
            & $-0.52^{+4.29}_{-4.42}$
            & $-15.56^{+4.38}_{-4.54}$
            & $-80.58^{+2.08}_{-2.24}$
            & $+115.75^{+8.51}_{-8.74}$
            & 9.74
            & $+28.89^{+6.32}_{-6.53}$
            & $-1.70^{+11.26}_{-12.19}$
            & $-15.48^{+35.97}_{-48.31}$
            & $+82.62^{+46.75}_{-55.94}$ \\
            
            \bottomrule
        \end{tabular}
    \end{table*}
    }

    Fig.~\ref{fig:sim_mem} and Fig.~\ref{fig:sim_bfe} present the reconstruction results for the MaxEnt and BFE methods, respectively. Both methods restore the input turbulence models with reasonable accuracy. The region of optimal fitting accuracy is approximately $1<\lg z<3$, while performance degrades at both lower and higher altitudes. This limitation arises because the response functions approach zero across all baselines near the surface and at high altitudes, preventing accurate reproduction of $C_n^2$ profile features in these regions. Aside from the common features observed in both methods, MaxEnt demonstrates larger bias and smaller variance relative to the reference models, whereas BFE exhibits the opposite behavior.

    To further assess the performance and accuracy of the two reconstruction methods, we compute the root mean square error (RMSE) of the $C_n^2$ profiles and the RE of the integrated seeing within each altitude range, as presented in Table~\ref{tab:sim}. The integrated seeing is satisfactory within the range $1 < \lg z < 3$, with RE typically below 10\%. Even in less sensitive altitude zones, the integrated values generally remain consistent with the true values. RMSE comparisons indicate that BFE slightly outperforms MaxEnt in most cases. Moreover, BFE is significantly less computationally intensive and typically requires only a few seconds. Therefore, BFE is preferred for processing observational data.

    The simulation results demonstrate that both methods remain effective and robust across a variety of profile models, even in the presence of appreciable measurement errors. This is especially true in the 10–1000~m range, which corresponds to the principal region of interest in this study.
    
\section{Results} \label{sec:result}

\subsection{Reconstruction Result} 
\label{sub:cn2}

    \begin{figure}
        \centering
        \includegraphics[width=0.75\textwidth]{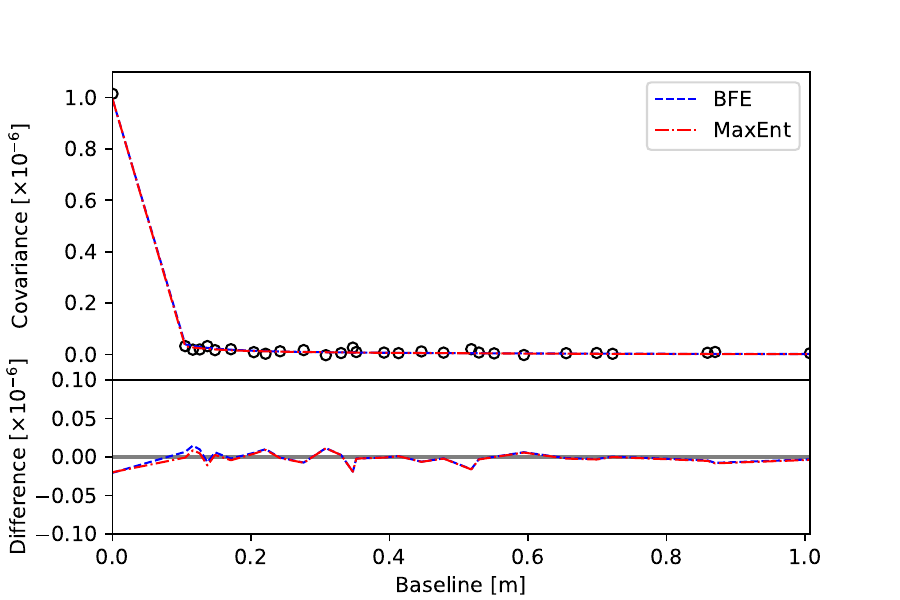}
        \caption{
        Upper panel: reconstructed covariances obtained using the MaxEnt and BFE methods. Black dots represent the measured covariances. Lower panel: difference between the reconstructed and measured covariances.
        }
        \label{fig:samcov}
    \end{figure}
    
    \begin{figure}
        \centering
        \includegraphics[width=0.75\textwidth]{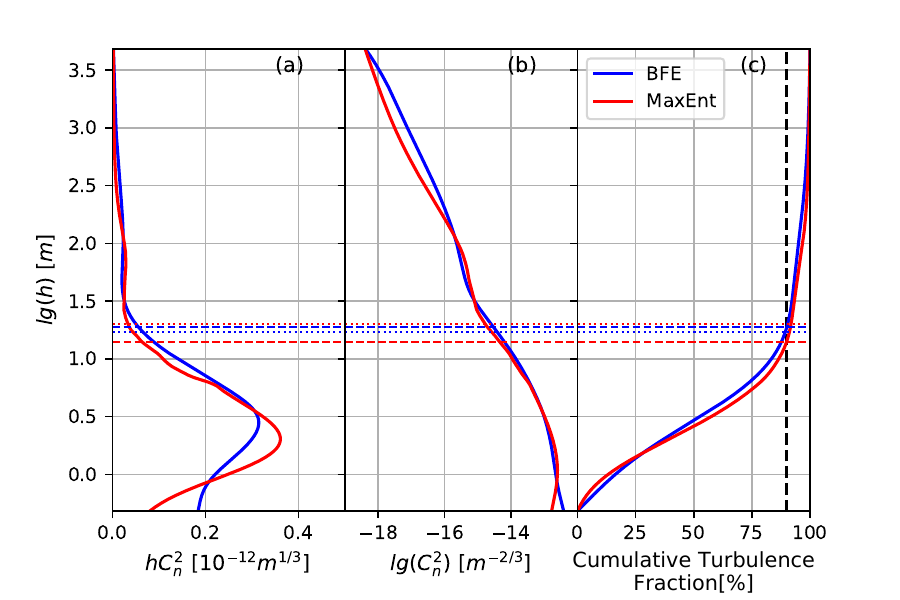}
        \caption{
        Panel (a): reconstructed $hC_n^2$ profiles obtained with MaxEnt and BFE. Panel (b): reconstructed $\log C_n^2$ profiles obtained with MaxEnt and BFE. Panel (c): the cumulative turbulence fraction, defined as the ratio of the integral of $C_n^2$ below a given height to its total integral. The dashed lines indicate the height below which the cumulative $C_n^2$ accounts for 90\% of the total optical turbulence. The dotted lines indicate the height at which the turbulence intensity is 1\% of the lowest elevation value.
        }
        \label{fig:samprofile}
    \end{figure}

    To demonstrate the turbulence reconstruction, we selected a 2-minute data record acquired by the KLTP on April 9, 2026, a clear night with minimal interference. Figure~\ref{fig:samcov} and Figure~\ref{fig:samprofile} show the reconstructed covariance and $C_n^2$ profile corrected to the zenith, respectively, obtained using both the MaxEnt and BFE methods. Both methods reproduce the measured covariance with reasonable accuracy, and the resulting profiles agree closely, particularly above 5~m. These results demonstrate the effectiveness of both approaches in reconstructing profiles from observational data. Figure~\ref{fig:samprofile}(c) presents the cumulative turbulence fraction, defined as the ratio of the integral of $C_n^2$ below a given height to its total integral. The atmospheric layer below 100~m accounts for 95.1\% of the total integrated $C_n^2$, substantially higher than at typical mid-altitude sites and comparable to Dome C. This observation aligns with turbulence characteristics inferred from theoretical analysis and previous field studies. However, no universally accepted criterion for defining boundary layer height has been established. For reference, two criteria adopted in prior Antarctic studies are indicated by dashed and dotted lines in Figure~\ref{fig:samprofile}: one is the height below which the cumulative $C_n^2$ reaches 90\% of the total optical turbulence \citep{Trinquet+2008}, and the other is the height at which the turbulence intensity falls to 1\% of the lowest elevation value \citep{Swain+2006}. Under these definitions, the boundary layer height in this example is estimated to be about 18.5~m above the surface (accounting for the 1-m height of the KLTP base), consistent with previous statistical results of 13.9~m \citep{Bonner+2010} and about 14~m \citep{Ma+2020}. If subsequent long-term monitoring confirms this feature, it could significantly benefit astronomical observations. Simulations may assess the feasibility of elevating telescopes on a tower exceeding 20~m or implementing a relatively simple GLAO system to overcome the boundary layer, potentially enabling observations under weak free-atmosphere turbulence and achieving excellent imaging quality.

    We emphasize that the results presented above are based on a single example and should be considered illustrative only. The limited operational period since installation, residual frost and snow affecting portions of the data, and occasional power-supply interruptions have resulted in a dataset that is insufficient for statistical analysis. The original plan involved simultaneous operation of the KL-DIMM and KLTP to validate $C_n^2$ measurements. However, KL-DIMM ceased operation before winter due to technical issues, making cross-validation infeasible. With continued data acquisition and reactivation of KL-DIMM after future repairs, we expect to draw more robust conclusions and obtain more accurate turbulence parameters to provide a comprehensive characterization of atmospheric turbulence at Dome A.

\subsection{Spatial and Temporal Correlation} \label{sub:cov}

    \begin{figure}
        \centering
        \includegraphics[width=0.8\linewidth]{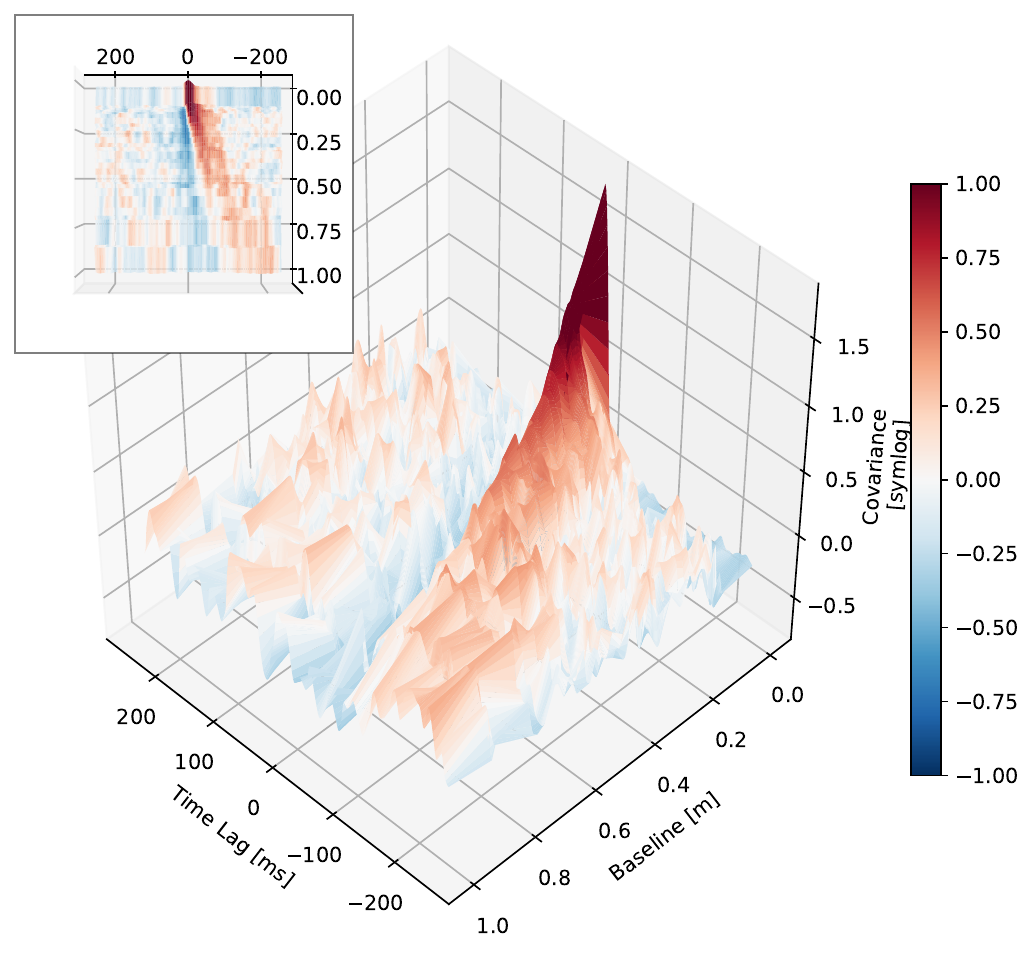}
        \caption{
        Spatial and temporal correlations among sensors derived from a representative observation on August 6, 2025. The x-axis and y-axis represent the time lag and baseline used in the covariance calculation, respectively. The z-axis and color denote the symmetric-log covariance $C_{sl}$ for the given baseline and time lag, where $C_{sl} \equiv \mathrm{Sign}(C)\,\lg(1+|C|/C_0)$, $C$ is the original covariance, and $C_0 = 5\times 10^{-8}$. The inset shows the corresponding top view, demonstrating an approximately linear correlation between baseline length (vertical axis) and peak time lag (horizontal axis).
        }
        \label{fig:cov}
    \end{figure}

    Fig.~\ref{fig:cov} presents the spatial and temporal correlations among sensors from a representative observation, demonstrating their dependence on baseline length and time lag in the covariance calculation. In contrast to typical records from a similar instrument at Paranal \citep{Tokovinin+2010}, covariances measured at Dome A decrease more rapidly with baseline length and are significantly smaller than the variance. Because the response functions for variance and covariance vary sharply at low altitudes (as shown in Figure~\ref{fig:res}), this behavior indicates strong near-ground turbulence, which contributes the majority of the total seeing. This observation is consistent with expectations and previous studies. Regarding the temporal characteristics, this record exhibits clear offset correlation peaks, and the peak time lag generally increases linearly with baseline length. Because the time lag is not constant across all records, instrumental or circuit effects are unlikely to be the cause. A likely explanation is the crosswind along the optical path. According to the Taylor frozen hypothesis \citep{Taylor+1938}, local turbulence can be considered frozen over short timescales, with the whole motion transported by crosswind and acting as a moving phase screen. This overall turbulent motion appears as an offset peak in time-correlation plots. SCIDAR exploits this phenomenon to profile wind speed and direction, where correlation plots naturally separate the effects of wind at different altitudes \citep{Osborn+2016}. However, for KLTP, crosswind impacts are intermingled, making it nearly impractical to extract wind profiles from temporal correlation properties.

\section{Future Work} \label{sec:fw}

\subsection{Relationship between Meteorological Parameters and Turbulence Profile} \label{sub:para}
    
    On the Antarctic Plateau, atmospheric temperature increases with height near the ice surface, resulting in the phenomenon known as temperature inversion \citep{Hudson+2005}. This temperature gradient suppresses buoyancy and vertical convection, resulting in a stable boundary layer where thermal turbulence is weak and wind-shear-induced mechanical turbulence dominates \citep{Wyngaard+2010}. In conclusion, temperature, wind, and pressure significantly affect atmospheric turbulence properties \citep{Hu+2019, Ma+2020, Petenko+2019}. Thus, investigation of the relationship between meteorological parameters and turbulence intensity is important. In fact, there exist several models, such as Meso-NH \citep{Lac+2018} and Weather Research and Forecasting Model (WRF) \citep{Skamarock+2019}, which utilize meteorological parameters to calculate turbulence profiles based on the Gladstone relation or its modifications \citep{Osborn+2018}:
    \begin{align}
        C_n^2 &= (\frac{80\times 10^{-6}P}{T^2})^2 C_T^2 \\
        C_n^2 &= (\frac{80\times 10^{-6}P}{T\theta})^2 C_T^2
    \end{align}
    where $P$ is pressure in hPa, $T$ is temperature in Kelvin, $\theta$ is potential temperature in Kelvin, and $C_T^2$ is the temperature structure constant, defined analogously to $C_n^2$. 

    To maximize model accuracy, site-specific calibration using turbulence monitors is essential \citep{Masciadri+2017}. With additional valid data collected by KLTP, the resulting profiles will help optimize atmospheric models and improve understanding of the relationship between meteorological parameters and atmospheric turbulence. This, in turn, may enable practical monitoring or forecasting of turbulence profiles using automatic weather stations or remote-sensing meteorological data \citep{Yang+2022}.
    
\subsection{Potential Improvements} \label{sub:improve}

    KLTP was specifically designed to withstand the harsh environment of the Antarctic Plateau. However, after an extended period of on-site operation, some sensor windows were still partially or completely obstructed by frost or snow during the cold winter, degrading data quality. To address this issue, several countermeasures are being considered: reducing the resistance of the ITO coating to increase heat power for defrosting during operation; applying an additional superhydrophobic surface (SHS) coating or a slippery liquid-infused porous surface (SLIPS) to the windows to inhibit frost adhesion \citep{Kreder+2016, Nistal+2024}; and implementing a more effective heating strategy to ensure uniform and adequate heating of each sensor column, as the previous strategy was intentionally conservative due to concerns about limited power availability.

    Additionally, because of the polar day-night cycle on the Antarctic Plateau, KLTP cannot measure turbulence profiles during the summer. However, the Sun may also serve as a light source for similar measurements in summer \citep{Beckers+1997}, given appropriate modifications. The main challenge lies in the substantial difference in radiative intensity between the Sun and the Moon. Utilizing photochromic or electrochromic materials as sensor windows offers a promising solution, as these materials can significantly alter their transmittance in response to changes in the light source, either passively or actively. Furthermore, dynamically adjusting the amplifier gain can prevent saturation during daytime or full Moon. With these adaptations, it may become possible to monitor turbulence conditions at Dome A year-round using a single instrument. We are currently investigating the feasibility of this approach.

    Another promising development for KLTP is a general-purpose version comprising a single-column sensor array mounted on an equatorial instrument that actively tracks the Moon's motion. \cite{Tokovinin+2010} and \cite{Fu+2024} have developed similar instruments. This design requires fewer sensors and enables extended observation times. Although it is unsuitable for unattended operation on the Antarctic Plateau, it provides a convenient and cost-effective solution for monitoring turbulence profiles at potential mid-latitude sites.
    
\section{Conclusion} \label{sec:conclusion}

    In this work, we developed the Kunlun Turbulence Profiler, an instrument for measuring atmospheric turbulence profiles using moonlight scintillation, and deployed it at Dome A on the Antarctic Plateau. Through detailed simulations and analysis of the available observational data, we obtained the following conclusions:

    (1)
    KLTP is a stationary lunar turbulence profiler specifically designed to accommodate atmospheric turbulence characteristics and withstand the harsh environment at Dome A. It features a passive tracking strategy and ITO-heated windows. According to Kolmogorov turbulence theory, vertical turbulence profiles are reconstructed by solving an inversion problem based on measured covariances. We proposed and evaluated two inversion algorithms, maximum entropy and basis function expansion. Simulations indicate both methods exhibited robustness in the 10–1000~m altitude range, with integrated seeing errors below 10\%. We selected BFE for regular operation for its superior computational efficiency and slightly lower reconstruction error. These simulations and experiments confirmed that KLTP provides an effective and robust approach for real-time turbulence monitoring and for characterizing the unique atmospheric turbulence structure on the Antarctic Plateau.

    (2)
    KLTP successfully obtained optical turbulence profiles at Dome A. Reconstructed $C_n^2$ profiles obtained using both MaxEnt and BFE methods showed excellent agreement. An illustrative example showed that the boundary layer contributed most of the total seeing, consistent with theoretical expectations and characteristics observed at Dome C. Spatial correlation analysis revealed that covariances decrease more rapidly with baseline length than at mid-latitude sites, thereby indicating the dominance of strong near-ground turbulence. Temporal correlation analysis illustrated the effect of crosswind motion along the optical path, consistent with the Taylor frozen hypothesis, although altitude-resolved wind profiling remained impractical. Additional observational data and cross-validation are needed to further substantiate the current preliminary results and provide a more comprehensive and reliable characterization of atmospheric turbulence at Dome A.

    (3)
    Previous studies revealed that meteorological parameters, including temperature, wind, and pressure, are strongly correlated with atmospheric turbulence. Several models employ these relationships to calculate and forecast turbulence profiles. Continued data collection will further characterize the Antarctic site, enable site-specific calibration, and support the refinement of these atmospheric models. However, the current dataset is limited by residual frost and snow interference, as well as the absence of concurrent KL-DIMM measurements for cross-validation. We expect to address these issues during future expeditions. Future work will focus on optimizing window heating and anti-ice coatings to mitigate frosting, exploring the feasibility of solar observations to extend the observable period, and developing a more compact equatorial tracking variant for remote site candidates at mid-latitudes.

    KLTP is currently operating at Dome A, and a next-generation instrument is under development, scheduled for installation during a subsequent expedition. With additional reliable observational data, statistical analyses can reveal the characteristics of turbulence profiles at Dome A. Moreover, clarifying the relationship between meteorological parameters and turbulence profiles may improve understanding of turbulence origins and enhance turbulence forecasts based on measured meteorological data. As Antarctic research infrastructure continues to develop, more large-scale optical/infrared telescopes are being planned, which may require AO systems to further improve imaging quality. Long-term turbulence profiles obtained from KLTP will enable simulations to evaluate the performance and effects of AO systems at Dome A. In conclusion, this work will contribute to the design, construction, and operation of future astronomical facilities on the Antarctic Plateau.

\begin{acknowledgments}

    We thank the 41st Chinese National Antarctic Research Expedition teams for their effort in setting up the KLTP instruments and servicing the PLATO-A observatory. This research is supported by the National Natural Science Foundation of China under grant Nos. 12373092, 11203039, 11403048, 11733007, and 11673037. It is also partially supported by the National Key Research and Development Program of China No. 2023YFA1608301 and the National Astronomical Observatories, Chinese Academy of Sciences (NAOC) under grant Nos. Y931190201, E4TG350101, and E4TG2001, the Scientific Instrument Developing Project of the Chinese Academy of Sciences under Grant No. PTYQ2026YZ0068, the Operation, Maintenance and Upgrading Fund for Astronomical Telescopes and Facility Instruments, budgeted by the Ministry of Finance of China (MOF) and administered by the Chinese Academy of Sciences (CAS), under Grant of the 2-metre Automated Rapid Response Telescope. M. B. C. Ashley is also supported by the Commonwealth of Australia under the Australia-China Science and Research Fund, the Australian Research Council and the Australian Antarctic Division, and the Australian National Collaborative Research Infrastructure Strategy administered by Astronomy Australia Limited.
    
\end{acknowledgments}    

\section*{Data Availability}

    The data underlying this article are available from the corresponding author upon reasonable request.

\bibliography{KLTP_PASP}{}
\bibliographystyle{aasjournalv7}

\end{document}